\documentclass[pdflatex,sn-mathphys-num]{sn-jnl}

\usepackage{graphicx}%
\usepackage{multirow}%
\usepackage{amsmath,amssymb,amsfonts}%
\usepackage{amsthm}%
\usepackage{mathrsfs}%
\usepackage[title]{appendix}%
\usepackage{xcolor}%
\usepackage{textcomp}%
\usepackage{manyfoot}%
\usepackage{booktabs}%
\usepackage{algorithm}%
\usepackage{algorithmicx}%
\usepackage{algpseudocode}%
\usepackage{listings}%

\theoremstyle{thmstyleone}%
\theoremstyle{thmstyletwo}%

\theoremstyle{thmstylethree}%

\begin{document}

\title[A roadmap for spin-polarized particle beams]{A roadmap for laser-plasma acceleration of spin-polarized protons and electrons}


\author*[1,2]{\fnm{Lars} \sur{Reichwein}}\email{l.reichwein@fz-juelich.de}

\author*[3]{\fnm{Liangliang} \sur{Ji}}\email{jill@siom.ac.cn}

\author*[2]{\fnm{Alexander} \sur{Pukhov}}\email{pukhov@tp1.hhu.de}

\author*[1,4]{\fnm{Markus} \sur{Büscher}}\email{m.buescher@fz-juelich.de}

\affil[1]{\orgdiv{Peter Grünberg Institut (PGI-6)}, \orgname{Forschungszentrum Jülich}, \orgaddress{\city{Jülich}, \postcode{52425}, \country{Germany}}}

\affil[2]{\orgdiv{Institut für Theoretische Physik I}, \orgname{Heinrich-Heine-Universität Düsseldorf}, \orgaddress{\city{Düsseldorf}, \postcode{40225}, \country{Germany}}}

\affil[3]{\orgdiv{State Key Laboratory of Ultra-intense Laser Science and Technology}, \orgname{Shanghai Institute of Optics and Fine Mechanics, Chinese Academy of Sciences}, \orgaddress{\city{Shanghai}, \postcode{201800}, \country{People's Republic of China}}}

\affil[4]{\orgdiv{Institut für Laser- und Plasmaphysik}, \orgname{Heinrich-Heine-Universität Düsseldorf}, \orgaddress{\city{Düsseldorf}, \postcode{40225}, \country{Germany}}}

\abstract{
High-energy, spin-polarized particle beams are relevant for many physics applications, ranging from nuclear physics to polarized fusion. Laser-plasma based accelerators provide significantly higher gradients than rf-based accelerators, but so far, preservation of polarization in such schemes has only been demonstrated for helium-3. In this paper, we describe a roadmap for the acceleration of spin-polarized protons and electrons from photodissociated hydrogen halide targets at the Shanghai Institute of Optics and Fine Mechanics together with the Forschungszentrum Jülich.
}


\maketitle

\section{Introduction}\label{sec:intro}

While plasma-based acceleration mechanisms like wakefield acceleration for leptons or Target Normal Sheath Acceleration for ions have been well-established over the last decades \cite{Daido_2012, Esarey2009}, one aspect having gained attention only more recently is the generation and acceleration of spin-polarized particle beams in these schemes.
In conventional accelerators, leptons gain this property essentially ``for free'', as they polarize themselves in storage rings due to the Sokolov-Ternov effect \cite{Ternov1995, Mane2005}. This is not an option for plasma-based schemes, and requires more involved schemes.
Nevertheless, producing such beams remains important for various applications, including deep-inelastic scattering to probe the nucleon structure \cite{Glashausser1979}, research beyond the Standard Model in scope of axion-like particles \cite{Chen2026}, or even polarized nuclear fusion. For the latter, Kulsrud \textit{et al.} realized that using polarized reactants improves the fusion cross-section for D-T fusion by a factor of 1.5 \cite{kulsrud_fusion_1982}. Other fusion reactions like p-${}^{11}$B exhibit similar improvement factors \cite{ahmed_nuclear_2014}. 

Here, we focus on the generation and acceleration aspects. An extensive review of plasma-based, polarized sources is given by Reichwein \textit{et al.} in Ref. \cite{Reichwein_2025}.

A first collaboration between the Shanghai Institute of Optics and Fine Mechanics (SIOM) and Forschungszentrum Jülich (FZJ) started around 2016/2017 and brought forward several theoretical works on the acceleration of polarized particle beams. Experimental progress was interrupted due to the Covid pandemic.
A first experiment on polarized helium-3 was conducted by the group of M. Büscher at GSI Darmstadt, providing first evidence that polarization is preserved during acceleration \cite{Zheng2026}.
The collaboration was recently formally re-established, and its next goal is realizing the first plasma-based sources of polarized protons and electrons.
In this paper, we present an overview of the plans for this collaboration. In Section \ref{sec:current}, we give an overview of the current status of polarized sources. The proposed target, photodissociated hydrogen halides, and their limitations, are described in Sec. \ref{sec:halides}. Different possible acceleration schemes are discussed in Sec. \ref{sec:acc}, and the preliminary roadmap in Sec. \ref{sec:road}.

\section{Current status of polarized sources}\label{sec:current}

The first proof-of-principle experiment for the acceleration of polarized particles using laser-plasma interaction has been conducted by Zheng \textit{et al.} \cite{Zheng2026}. This first experiment used nuclear-polarized helium-3, in part because polarizers for this nucleus are commercially available.
In the case of this experiment, the polarizer was borrowed from the University of Mainz.
It uses Metastability Exchange Optical Pumping (MEOP) to produce gas with a polarization of $\sim 75\%$. This gas can be filled into small vessels with 3 bar pressure; polarization is preserved provided that a magnetic holding field is used \cite{fedorets_high-density_2022}.

The acceleration campaign itself was conducted at GSI Darmstadt using the PHELIX laser. Due to the length of the gas jet and the laser parameters, instead of a forward-directed beam, the helium ions were predominantly accelerated at $\pm 90$ degrees. Two polarimeters were placed accordingly.
The polarimeters consist of a deuterated polyethylene foil which is used to measure a spin-dependent fusion reaction: the incoming helium-3 ions are subject to the reaction $\mathrm{D}(^{3}\vec{\mathrm{He}}, \alpha) p$. When the helium ions are polarized, the emission of the reaction products is asymmetric. This is measured with CR-39 plates placed at different sides.
The observed asymmetry changes sign when the target polarization is reversed, which indicates that polarization is indeed preserved during laser-matter interaction.
A second, ongoing campaign will repeat these measurements with a shortened gas jet, which will produce more forward-directed beams for better statistics.

Beyond this experiment, we are not aware of other experimental results on polarized beams from plasma-based sources. For electrons, the LEAP project at DESY pursues a proof-of-principle experiment which is likewise based on pre-polarized hydrogen halides \cite{Stehr2025}. The next step will therefore be to go to other particle types, namely protons and electrons. Our collaboration aims to measure both using hydrogen halide targets, starting with protons, as detailed over the coming sections.

\section{Polarized hydrogen halide targets and their limitations}\label{sec:halides}

For the upcoming experiments at SIOM, the goal is the acceleration of polarized protons and electrons. The method is based on the photodissociation of hydrogen halides. The various hydrogen halides differ in their dissociation cross-section; we will focus on HCl for the description and later experiments.
The method for pre-polarizing gas jets has been developed by the groups of T.P. Rakitzis and D. Sofikitis in Greece \cite{Rakitzis2003, Sofikitis2018}, with whom we collaborate on targets for laser-plasma interaction \cite{Sofikitis2025}.

The HCl gas is irradiated with a circularly-polarized, ultraviolet (213 nm) laser pulse which imparts polarization on the electron of the hydrogen component. The chlorine electrons remain essentially unpolarized. Due to hyperfine coupling, the polarization will oscillate between the proton and the electron of the spin-polarized hydrogen (SPH) with a period of $T \approx 0.7$ ns.
The degree of polarization that can be reached depends on the molecules' orientation. Aligning the bonds with an additional, infrared pulse before dissociation increases the polarization significantly \cite{Huetzen2019}.
Once the target is prepared, using it as a source of polarized protons is relatively straightforward: the accelerating laser ``only'' needs to be timed in accordance with the hyperfine oscillation, i.e. it has to arrive when the polarization has been transferred to the proton. 

For electrons, acceleration is more challenging: since polarization is only transferred to the hydrogen component, the target still contains a large amount of unpolarized chlorine electrons in the same interaction volume. In order to inject only the polarized particles, some selection process is required.
This can in principle be done by using multiple dissociation pulses: in Ref. \cite{Sofikitis2025}, Sofikitis \textit{et al.} propose to dissociate the HCl in a channel with diameter $d_1$. Subsequently, the fragments will fly out of the channel volume, leaving behind an evacuated channel. Repeating the dissociation process with a second pulse for a larger channel diameter $d_2 > d_1$, the lighter hydrogen atoms will fly back into the evacuated channel first. 
Once the small channel is only filled with SPH, other pulses may be used to ionize it and accelerate the electrons. While the required timing of dissociating and accelerating pulses is manageable, the crucial challenge lies in the attainable interaction volume and densities, limiting the possible acceleration schemes. We discuss this in more detail in section \ref{sec:acc}.

Despite the challenge of removing the unpolarized halogen electrons, the approach of using hydrogen halides as the source of polarized electrons currently seems to us to be the most promising. Other schemes not reliant on hydrogen halides have been proposed, but they require different laser wavelengths due to differences in their cross sections or cannot be used to generate sufficiently high-density beams at the moment.

\section{Acceleration pathways}\label{sec:acc}

As discussed in the previous section, the HCl target may be used as both a proton and an electron source. However, due to the presence of unpolarized chlorine electrons, wakefield acceleration of electrons is more challenging, making proton acceleration a sensible first step.

\subsection{Protons}
 
 In the case of the helium-3 target, due to the gas jet and laser pulse parameters, the observed acceleration occurred in the form of a Coulomb explosion at $\pm 90$ degrees instead of a forward-directed beam. Simulations by Gibbon \textit{et al.} showed that shortening the gas jet produces more forward-directed beams \cite{Gibbon2022}, enabling the use of a single polarimeter and resulting in better statistics. This approach is used for a follow-up experiment on the helium-3 target at GSI Darmstadt.

 Similarly, for the HCl targets we will be restricted to sub-critical-density acceleration, albeit with the significantly shorter pulses of SULF. One possible mechanism, Magnetic Vortex Acceleration (MVA), has been investigated in multiple particle-in-cell simulation studies \cite{Jin2020, Reichwein2022, Reichwein2026mva}.
 The results show that polarization is preserved to a high degree, but also that increasing laser intensity comes at the cost of polarization. The simulations of Ref. \cite{Jin2020} indicate that for 1.34 PW, $\sim 82\%$ of the initial polarization is retained, while for 21.5 PW, this value drops to approx. 56\%. Thus, we plan to start at petawatt-level power.
 As an alternative to MVA, Collisionless Shock Acceleration (CSA) may be used \cite{Yan2022, Yan2022a, Reichwein2024}. A solid foil can be placed in front of the polarized gas jet, such that the driving laser does not directly irradiate the target, but instead heats up the foil, resulting in the formation of an electrostatic shock. The ions are reflected by the shock wave and accelerated to high energies. This setup has also been used for the second campaign on polarized helium-3 besides using a shorter gas jet. Simulations (for helium-3) have shown that CSA could also be employed for high-intensity laser pulses with $a_0 > 100$ without sacrificing beam polarization \cite{Reichwein2024}.

\subsection{Electrons}

The first simulation studies on wakefield acceleration of polarized electrons studied downramp injection for laser- and beam-driven setups \cite{Wu2019lwfa, Wu2019pwfa, Wen2019}, already motivated by HCl as a possible target. What was not considered, however, were the restrictions concerning the presence of chlorine electrons and limitations in attainable target density. These restrictions were also neglected in other publications which proposed schemes like colliding-pulse injection \cite{Bohlen2023, Gong2023}. 
If the hydrogen is spatially separated from the chlorine, densities far below the full gas jet density remain, strongly hindering injection. If they are not separated, unpolarized chlorine electrons are injected as well and decrease the witness polarization substantially.

In Ref. \cite{Sofikitis2025}, these restrictions were accounted for for the first time, and the channel geometry was proposed. The included particle-in-cell simulations demonstrated that electron acceleration from such a target with a single, long-wavelength laser pulse, could only generate $P \approx 22 \%$. This is due to both the limited initial polarization and the depolarization during injection, compared to the idealized studies which start from a fully polarized plasma.

An alternative to the pre-polarized target approach was given by Nie \textit{et al.} in Refs. \cite{Nie2021, Nie2022} in the form of a plasma photocathode: the wakefield is driven by an electron beam in, e.g., an ytterbium gas. A circularly-polarized laser pulse is then used to locally ionize a specific orbital ($4f^{14}$ for ytterbium) directly inside the cavity. In Ref. \cite{Nie2022}, the ytterbium target yields up to $P \sim 56\%$.

Eventual applications for the polarized electron beams would, however, require $P > 70 \%$, which is readily produced by conventional GaAs photocathodes \cite{Litvinenko2026}. Using conventional pre-polarized sources and injecting them into wakefields has been proposed, e.g., in \cite{Farmer2026, Adli2026}, but no experimental proof-of-principle exists as of now due to the lack of facilities with access to both photocathodes and laser infrastructure. Therefore, further efforts are required to bring plasma-based polarized sources to a comparable level.

More recently, a state-selected plasma photocathode \cite{Reichwein2026state} was proposed as a hybrid approach, using the pre-polarized HCl gas as well as the plasma photocathode concept. After dissociation, the chlorine component is excited using two additional pulses (VUV + VIS) in a STIRAP (``stimulated Raman adiabatic passage'') scheme \cite{Bergmann1998, Vitanov2017}. This effectively lowers the first ionization energy of chlorine substantially. Using an electron beam, a wakefield can then be driven solely using the Cl$^{1+}$ level without affecting the SPH component. A conventional, weak laser pulse is then used to ionize the polarized electrons inside the wakefield, producing witness beams that retain more than $90 \%$ of the initial polarization.
This scheme would also ease limitations due to alignment with the channel structure of \cite{Sofikitis2025}. Nevertheless, electron acceleration remains, for now, the most challenging aspect of the pre-polarized sources.

\begin{figure}[hbtp]
    \centering
    \includegraphics[width=\textwidth]{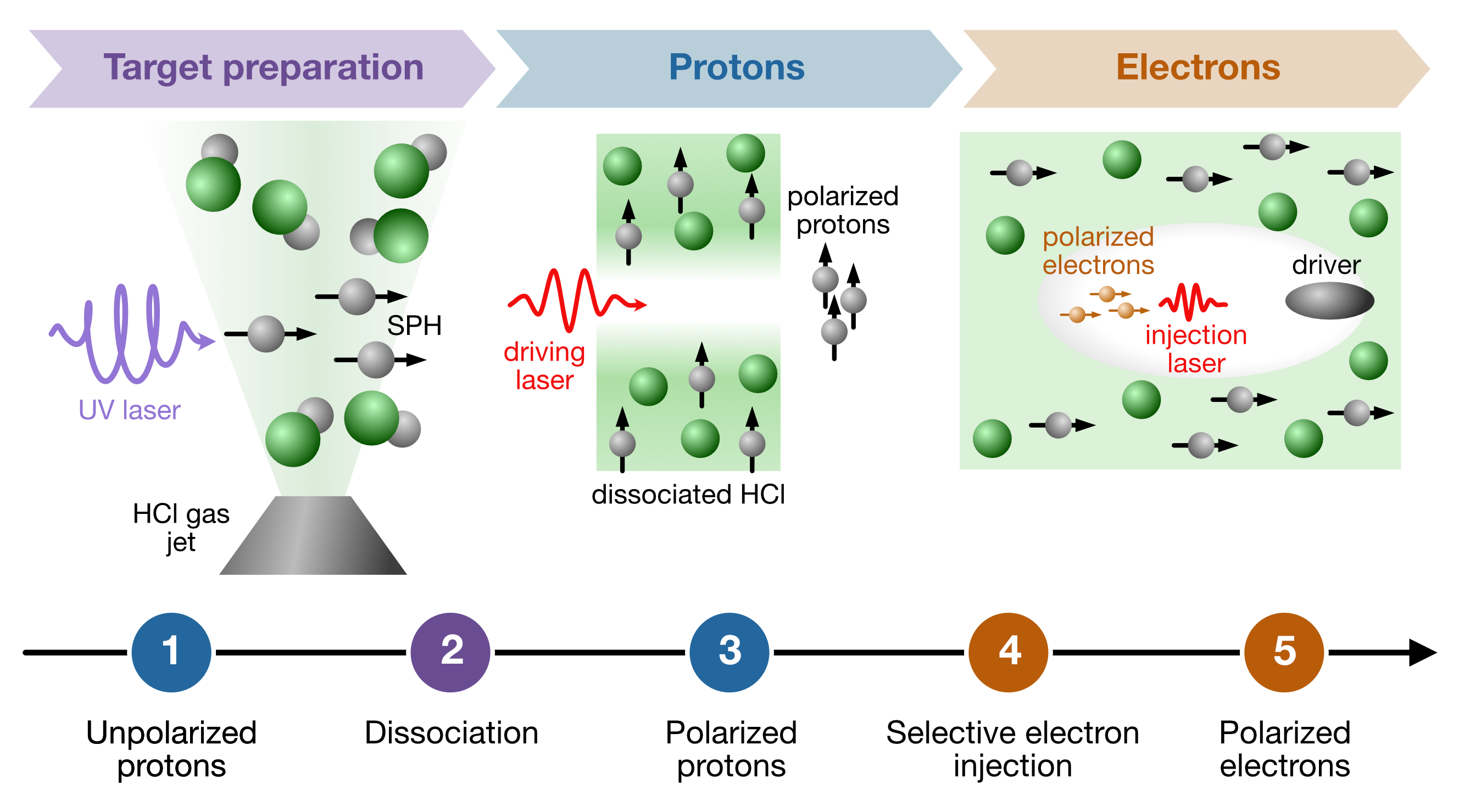}
    \caption{\label{fig:roadmap}Schematic visualization of the roadmap: photodissociation of HCl molecules using a UV laser pulse produces spin-polarized hydrogen (SPH). Due to the hyperfine oscillation, this can be used for generating either polarized protons or polarized electrons. The latter requires separation of the polarized hydrogen electrons from the unpolarized chlorine electrons, e.g. using a state-selected plasma photocathode approach, as discussed in the main text.}
\end{figure}

\section{Experimental roadmap at SULF} \label{sec:road}

The collaboration between SIOM and FZJ aims to realize the acceleration of both polarized protons and electrons. It will make use of the infrastructure in Shanghai which consists, e.g., of the SULF laser and the planned SEL \cite{Liang2020, Li2025}. SULF has already been demonstrated to accelerate protons to energies above 60 MeV from thin foils \cite{Li2022}. SEL is still under construction and aims for 100 PW.
The additional required lasers for photodissociation are commercially available.
The planned stages are summarized in Tab. \ref{tab:road} and visualized in Fig. \ref{fig:roadmap}. As each stage depends on the results of the previous one, we give their order rather than a fixed schedule.

The first test will be conducted with unpolarized HCl. This will enable us to figure out handling of the gas and its effects on the nozzles etc.
In the first run, we will focus on the acceleration of protons, as these do not require a selective injection mechanism.

The required polarimeters can be built up for the same run. The final polarized target should not affect the beam dynamics, so the polarimeter can already be adapted to the beams the laser-target interaction will produce. The unpolarized run will function as a sanity check: the polarimeter should measure zero for that case.
It also serves as a reference for the polarized run: there, undissociated HCl (and, in case an additional foil is used for CSA, its contamination layer) will contribute unpolarized protons, decreasing the measured asymmetry.

\begin{table}[t]
\caption{Stages of the experimental roadmap.}\label{tab:road}%
\begin{tabular}{@{}p{0.17\textwidth}p{0.25\textwidth}p{0.24\textwidth}p{0.24\textwidth}@{}}
\toprule
Stage & Criterion for completion  & Main risks & Fallback\\
\midrule
1. Unpolarized protons at SULF & Reproducible proton beam in energy range of polarimeter & Density too low for MVA & Implement foil-based CSA scheme \\
2. Dissociation   & Polarization and dissociated fraction measured in gas jet  & Incomplete dissociation, low polarization without bond alignment  & Additional alignment pulse  \\
3. Polarized protons   & Measure significant asymmetry that changes sign with initial polarization direction   & Dilution by unpolarized protons, limited statistics  & Accumulation over more shots  \\
4. Selective electron injection   & Injected charge stems predominantly from hydrogen   & driver quality, synchronization of laser pulses  & Channel geometry with lower charge  \\
5. Polarized electrons   & Measure non-zero electron polarization that changes sign with initial polarization direction   & low charge, energy spread  & optimization of injection scheme  \\
\botrule
\end{tabular}
\end{table}

The helium-3 polarimeter of the campaign in Ref. \cite{Zheng2026} cannot be used for proton polarimetry, as it relies on a specific fusion reaction. A fitting polarimeter was, however, already employed for a first polarization measurement of laser-accelerated protons at the Arcturus laser in Düsseldorf. It used elastic scattering with a known analyzing power; since the foil target was unpolarized, no polarization was measured in that case \cite{Raab2014}.
A polarimeter based on $\mathrm{CH}_2$ foils for higher-energy protons ($\geqslant 45$ MeV) has been calibrated at COSY-Jülich \cite{Buescher2020}.
For electrons, Compton transmission polarimetry is a suitable option which has also been proposed by the LEAP project \cite{Stehr2025}. Going to energies higher than tens of MeV, other polarimetry approaches would be necessary \cite{Reichwein_2025}.

When the unpolarized runs are successfully finished and the polarimeter is commissioned, the polarized proton run can be conducted. 
The polarized run relies on the installation of the necessary photodissociation laser, and implementation of the correct timings.
This will be, to our knowledge, the first experimental campaign on laser-plasma-accelerated polarized protons.

Based on the final target parameters that can be achieved, the theoretical part of the project will develop a plan for the most feasible injection mechanism for electron wakefield acceleration.
Once identified, the necessary setup will be built and finally tested. 
With the current state of research on pre-polarized sources, a beam-driven wakefield approach seems to be the most promising. Since the facilities at SIOM do not have a separate, conventional beam source, a usable driver could be generated in a hybrid LWFA-PWFA scheme \cite{Hidding2019}.

The main goal of the electron campaign will be to verify that the polarization of the witness electrons is indeed preserved during injection and wakefield acceleration. Optimization of the produced beams with respect to energy gain, energy spread and emittance is a secondary goal that will be focused on in subsequent studies.

\section{Conclusion}\label{sec:conclusion}

In this overview, we have outlined the plans for the first tests on plasma-based acceleration of spin-polarized protons and electrons at the Shanghai Institute of Optics and Fine Mechanics (SIOM) in collaboration with Forschungszentrum Jülich (FZJ).
The general approach relies on the photodissociation of hydrogen halides like HCl using circularly-polarized, ultraviolet light. 
The acceleration of protons will be the first step; wakefield acceleration of electrons is the logical second step, as the targetry is more challenging. SIOM has the necessary infrastructure to realize both. Recent results on polarized helium-3 obtained at GSI Darmstadt by the Jülich group lead us to believe that plasma-based schemes will feasibly work for other particles as well.
The polarized proton run at SULF will be the first test of this. In the long term, such sources could provide access to polarized beams for several applications, ranging from nuclear physics to polarized fusion.

\backmatter

\bmhead{Author contributions}

All authors contributed equally to the manuscript.

\bmhead{Acknowledgements}

M.B. acknowledges support by the CAS President’s International Fellowship Initiative.

\bmhead{Data availability}

Not applicable.

\section*{Declarations}

\bmhead{Competing interests}

The authors declare no competing interests.

\bibliography{bib_roadmap}

\end{document}